\documentclass[aps,physrev,twocolumn,groupedaddress]{revtex4-2}
\usepackage{dcolumn}
\usepackage{graphicx}
\usepackage{hyperref}

\newcommand{\hw}[1]{\hbar\omega_{#1}}
\newcommand{\ata}[1]{a_{#1}^{\dagger}a_{#1}}
\newcommand{\atataa}[1]{a_{#1}^{\dagger}a_{#1}^{\dagger}a_{#1}a_{#1}}
\newcommand{\hwata}[1]{\hw{#1}\ata{#1}}
\newcommand{\kerr}[1]{\frac{\hbar K_#1}{2}\atataa{#1}}
\newcommand{\xKerr}[2]{\hbar\chi_{#1#2}\ata{#1}\ata{#2}}

\begin{document}

\title{Manhattan-Style Josephson Junction Arrays for Compact Low-Loss Quantum Circuits}

\author{Leo Tuuliainen}
\email[]{leo.tuuliainen@vtt.fi}
\affiliation{VTT Technical Research Centre of Finland, P.O. Box 1000, FI-02044 VTT, Finland}

\author{Jukka-Pekka Kaikkonen}
\affiliation{VTT Technical Research Centre of Finland, P.O. Box 1000, FI-02044 VTT, Finland}

\author{Richa Mitra}
\affiliation{VTT Technical Research Centre of Finland, P.O. Box 1000, FI-02044 VTT, Finland}

\author{Elsa T. Mannila}
\affiliation{VTT Technical Research Centre of Finland, P.O. Box 1000, FI-02044 VTT, Finland}

\author{Jorden Senior}
\affiliation{VTT Technical Research Centre of Finland, P.O. Box 1000, FI-02044 VTT, Finland}

\author{Mikael Kervinen}
\email[]{mikael.kervinen@vtt.fi}
\affiliation{VTT Technical Research Centre of Finland, P.O. Box 1000, FI-02044 VTT, Finland}

\date{\today}

\begin{abstract}
Compact, low-loss inductors are essential components of superconducting quantum circuits, with applications in resonators, amplifiers, filters, qubits, and coupling elements. However, simultaneously achieving a small device footprint, low microwave loss, and fabrication robustness remains challenging with conventional inductor implementations. Josephson junction arrays (JJAs) fabricated using the Manhattan technique offer an approach that combines relatively compact dimensions with a robust fabrication process. Here, we investigate the microwave performance of Manhattan-style JJAs incorporated into lumped-element resonators. Using microwave scattering measurements, we measure internal quality factors exceeding $Q_i=10^6$ at the single-photon level. Furthermore, when operated as bosonic qubits coupled to ancillary transmons, the JJA resonators exhibit quality factors exceeding $Q=3.5\times10^6$. These results establish Manhattan-style JJAs as promising compact, low-loss inductive elements for high-coherence superconducting quantum circuits.
\end{abstract}


\maketitle

\section{\label{sec:intro}Introduction}
Inductive elements are essential building blocks of superconducting quantum circuits, including qubits, resonators, filters, amplifiers, and couplers~\cite{blais2021circuit}. As superconducting quantum processors scale toward increasingly complex architectures, there is a growing demand for inductors that combine a compact footprint, low microwave loss, and robust fabrication. In addition, the inductive nonlinearity must be tailored to the intended application, with weakly nonlinear or nearly linear inductors required for many circuit elements.

Various approaches have been developed to realize large inductances, particularly for superinductors, which exhibit impedances exceeding the superconducting resistance quantum, $R_Q=h/(2e)^2\approx6.5~\text{k}\Omega$. These approaches commonly exploit geometric, kinetic, or Josephson inductance. Geometric inductors~\cite{peruzzo2020surpassing, peruzzo2021geometric, hassani2023inductively}, formed from superconducting metal wires, exhibit weak nonlinearity but require relatively large device footprints with several millimeters of wire needed to achieve inductances on the order of $10~\mathrm{nH}$. More compact inductors can be realized using the high kinetic inductance of disordered superconductors such as TiN and NbN~\cite{shearrow2018atomic, frasca2023nbn}. However, single-photon internal quality factors reported for resonators incorporating these materials have generally remained below $10^6$. Granular aluminum combines compact dimensions with low microwave loss~\cite{grunhaupt2019granular, schlager2025fabrication, khorramshahi2025high, gupta2025low, roy2026magnetic, winkel2026anomalous, torras2025superinductor}. Recent demonstrations have achieved internal quality factors of $Q_i\approx4\times10^6$ for an $8$-nH inductor comprising approximately $200~\text{\textmu m}$ of granular aluminum~\cite{gupta2025low, winkel2026anomalous}. However, its electrical properties depend on the microscopic grain structure, placing stringent requirements on material deposition and process control.

Josephson junction arrays (JJAs) provide an alternative approach to realizing compact, low-loss inductors~\cite{pop2010measurement, masluk2012microwave, bell2012quantum, mukhopadhyay2023superconductivity, ranni2023high, kuzmin2023tuning, junger2025implementation, kreuzer2026stacked, manset2026hyperinductance, wolff2026structural}. Their inductance and nonlinearity can be engineered through the junction parameters and array geometry. For a series array of identical junctions, the total linear inductance increases proportionally to the number of junctions $N$, while the effective nonlinearity is suppressed as $1/N^2$. JJAs have been widely employed as superinductors in fluxonium qubits~\cite{manucharyan2009fluxonium, somoroff2023millisecond, mencia2024integer, randeria2024dephasing, wang2025high, singh2026fast, azar2026characterization}. Typically, these arrays are fabricated using the Dolan-bridge technique, while alternative approaches based on vertically stacked junctions have also been demonstrated~\cite{kreuzer2026stacked, manset2026hyperinductance}. However, these approaches require suspended resist structures or multilayer processing, motivating alternative techniques that retain the electrical properties of JJAs while reducing fabrication complexity.

Here, we investigate the loss and coherence properties of one-dimensional JJAs fabricated using a Manhattan-style process. The Manhattan technique enables junction fabrication without suspended resist bridges, potentially offering more robust and reproducible fabrication of large junction arrays. We characterize the arrays by incorporating them into lumped-element resonators, referred to as junction-array resonators (JARs).  First, we investigate JARs directly coupled to a transmission line using microwave scattering measurements, obtaining internal quality factors exceeding $Q_i=10^6$ at the single-photon level. Second, we dispersively couple JARs to ancillary transmon qubits, enabling their operation as bosonic qubits~\cite{reagor2016quantum, kudra2022robust, sivak2023real, copetudo2024shaping, putterman2025hardware}. This configuration allows time-domain characterization and state-resolved measurements of individual Fock states of the JAR. Time-domain measurements reveal average quality factors exceeding $Q=3.5\times10^6$ and phase-coherence times of $T_2\approx100~\text{\textmu s}$. The energy-relaxation measurements also exhibit non-exponential decay consistent with the influence of quasiparticle dynamics. These results demonstrate the suitability of Manhattan-style JJAs as compact, low-loss inductive elements for superconducting quantum circuits, such as bosonic quantum memories.

\section{\label{sec:design}Device architecture}
\begin{figure}[t]
\includegraphics[width=\columnwidth]{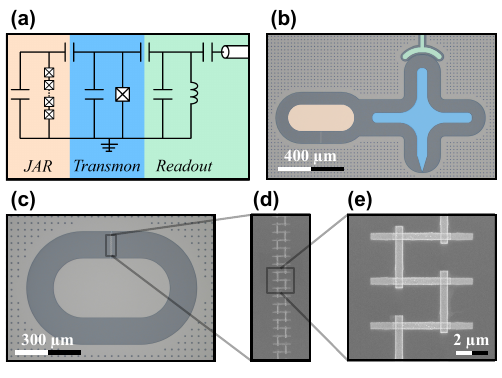}
\caption{\label{fig:1}Junction array resonator (JAR) device architecture. (a) Equivalent circuit of the bosonic-qubit device. (b) False-color optical micrograph of the bosonic-qubit device. (c) Optical close-up of the JAR, showing the central Nb island connected to ground through the junction array. (d) Scanning electron micrograph of the Manhattan-style junction array. (e) Close-up view of the array junctions.}
\end{figure}

The junction-array resonator (JAR) consists of a niobium island on a high-resistivity silicon substrate connected to ground through a Manhattan-style Josephson junction array, forming a lumped-element LC resonator [Fig.~\ref{fig:1}(c)]. The junction array typically consists of $N=50$ junctions connected in series providing a total inductance of $L\approx15~\mathrm{nH}$. Together with an effective shunt capacitance of $C\approx90~\mathrm{fF}$ obtained from electromagnetic simulations, this results in a resonant frequency of $\omega_J/2\pi = 1/(2\pi\sqrt{LC}) \approx4$~GHz. The anharmonicity can be estimated from the charging energy as
\begin{equation}
K_J/2\pi\approx \frac{-e^2}{2hC}\frac{1}{N^2}\approx-90~\mathrm{kHz}
\label{eq:kj}.
\end{equation}

For transmission-line measurements, multiple JARs are coupled to a common transmission line, enabling their characterization on a single chip. To enable bosonic-qubit operation, the JAR is capacitively coupled to an ancilla transmon, which is further coupled to a readout resonator [Fig.~\ref{fig:1}(a)-(b)]. The readout resonator is realized as a $\lambda/4$ coplanar waveguide resonator, which is in turn coupled to a transmission line. All drive pulses are applied through the common transmission line. This configuration enables time-domain characterization and photon-number-resolved measurements of the JAR. Additional details of the device parameters and fabrication procedures are provided in Appendices~\ref{app:params} and~\ref{app:fab}, respectively.

\begin{figure}[t]
\includegraphics[width=\columnwidth]{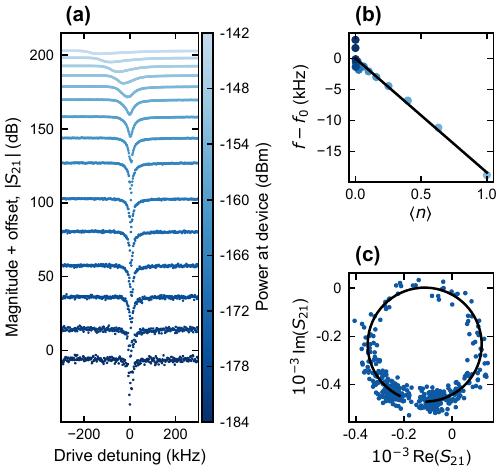}
\caption{\label{fig:2}Transmission-line-coupled JAR characterization. (a) Microwave scattering response of a JAR resonance versus drive power. The power increment between traces is 3 dB, and the traces are vertically offset by their depth for clarity. The frequency axis is plotted as detuning from $f_0=4.32\,\mathrm{GHz}$. Single-photon power is estimated to be $-153~\mathrm{dBm}$. (b) Resonance frequency shift versus average photon number. The linear fit yields the anharmonicity $K_J/2\pi=(-18\pm1)\,\mathrm{kHz}$. (c) Complex-plane circle fit to the resonance near $\langle n\rangle=0.01$, yielding internal and coupling quality factors $Q_i=(1.65\pm0.32)\times10^6$ and $Q_c=(87\pm1)\times10^3$.}
\end{figure}

The devices are characterized in a dilution refrigerator with a base temperature below $10~\mathrm{mK}$. Microwave measurements are performed in a transmission configuration, with the input signal attenuated by more than $70~\mathrm{dB}$ across successive temperature stages. The transmitted signal is amplified using a traveling wave parametric amplifier followed by a cryogenic transistor amplifier. To minimize magnetic interference and stray radiation, the devices are enclosed within multiple layers of magnetic and radiation shielding. A schematic of the experimental setup is provided in Appendix~\ref{app:setup}.

\section{\label{sec:results}Results}

\begin{figure*}[t]
\includegraphics[width=\textwidth]{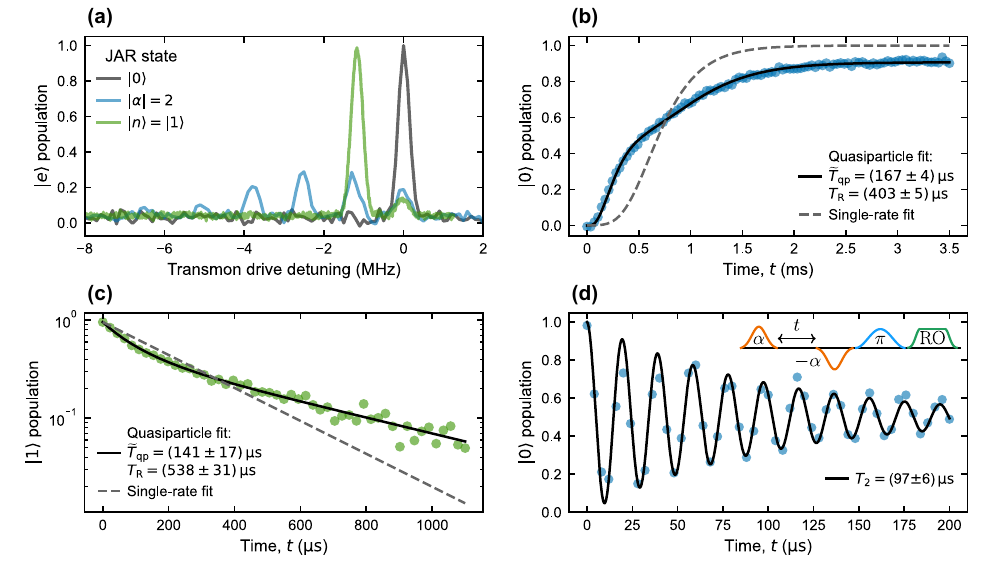}
\caption{\label{fig:3}Bosonic-qubit JAR characterization. JAR and transmon eigenstates are labeled with numbers ($|0\rangle$, $|1\rangle$) and letters ($|g\rangle$, $|e\rangle$) respectively. (a) Photon-number splitting of the ancilla transmon transition for three prepared JAR states. Adjacent peaks are separated by the dispersive shift $\chi_{Jt}/2\pi=1.2\,\mathrm{MHz}$. (b) Energy relaxation from an initial coherent state ($|\alpha_0|\approx3$). The dashed curve is a fit to Eq.(\ref{eq:decay}). (c) Energy relaxation of the single-photon Fock state $|1\rangle$. The dashed line is an exponential fit $\exp(-\kappa t)$, and the solid curve is a fit to Eq.(\ref{eq:decay_qp}). (d) Ramsey measurement of coherent-state phase coherence for $|\alpha_0|=0.83$. The inset shows the pulse sequence for the measurement.}
\end{figure*}

\subsection{\label{sec:res_JAR_TL}Transmission-line-coupled JARs}
We characterize the transmission-line-coupled JARs by measuring their complex transmission response ($S_{21}$) in a hanger configuration. The resulting frequency spectrum exhibits notch-type resonances [Fig.~\ref{fig:2}(a)] with internal quality factor exceeding $Q_i>10^6$ at powers below the single-photon level. The \(Q_i\) is extracted using the circle-fitting procedure~\cite{probst2015efficient}, as illustrated in Fig.~\ref{fig:2}(c). The large over-coupling to the transmission line $Q_i/Q_c>10$ increases the uncertainty of the extracted internal quality factor~\cite{rieger2023fano}. Nevertheless, the measured $Q_i \gtrsim 10^6$ matches conventional coplanar waveguide resonators fabricated on the same chip (Appendix~\ref{app:powersweep}), demonstrating the low microwave loss of the junction arrays.

At higher input powers, the resonance frequency shifts towards lower frequencies and the resonance broadens [Fig.\ref{fig:2}(a)]. We observe a linear shift of the resonance frequency as a function of the photon number [Fig.\ref{fig:2}(b)]. This power-dependent frequency shift reflects the intrinsic nonlinearity of the JAR, which is quantified by its anharmonicity. To estimate the anharmonicity $K_{J}$, a linear fit is made to the extracted resonance frequencies based to the Hamiltonian of the Duffing oscillator model:
\begin{eqnarray}
    H &&= \hw{J}a^\dagger a + \frac{\hbar K_J}{2}a^\dagger a^\dagger aa,
    \nonumber \\
    &&= \hbar\left[\omega_J+\frac{K_J}{2}\left(a^\dagger a-1\right)\right]a^\dagger a,
    \label{eq:oscillator}
\end{eqnarray}
where $a^\dagger$ and $a$ are the creation and annihilation operators of the JAR mode, respectively.  The resulting first-order anharmonicity is $K_J/2\pi\approx-20$~kHz, confirming the diluted non-linearity. The measured value is smaller than the theoretical prediction of $-90~\mathrm{kHz}$, likely because the simplified model [Eq.~(\ref{eq:kj})] neglects the capacitance of the junctions to the ground and self-capacitance, which can reduce the Kerr nonlinearity of the fundamental mode~\cite{weissl2015kerr}.

The power-dependent frequency shift is already appreciable around the single-photon level, which is expected since a coherent state with average photon number $\langle n \rangle=1$ has 26~\% probability for $n>1$. At higher powers, the anharmonicity-induced broadening leads to an overestimation of the resonance linewidth and, consequently, an underestimation of $Q_i$. We therefore extract $Q_i$ from measurements at $\langle n \rangle\approx0.01$, where the response is well described by the linear-resonator model, and determine $K_J$ by fitting data up to $\langle n \rangle\approx1$.

\subsection{\label{sec:res_JAR_BQ}Bosonic qubit JARs}
In the bosonic-qubit configuration, the dispersive coupling between the JAR and the ancilla transmon produces a photon-number-dependent shift of the transmon transition frequency [Fig.\ref{fig:3}(a)]. This enables photon-number-selective rotations of the transmon using frequency-selective microwave pulses, allowing the Fock-state populations of the JAR to be inferred from measurements of the transmon excited-state population~\cite{the_reinhold2019}. 

We characterize the energy relaxation of the JAR in the time domain by preparing an initial state and monitoring its population decay. For an initial coherent state $|\alpha_0|\approx3$, we monitor the vacuum-state population $P_0$, which starts near zero and increases toward unity as the energy in the resonator decays [Fig.~\ref{fig:3}(b)]. Assuming a single-photon loss rate constant in time, the vacuum-state population follows~\cite{reagor2016quantum}
\begin{eqnarray}
    P_0(t) = \exp\left(-|\alpha_0|^2e^{-\kappa t}\right)
    \label{eq:decay}.
\end{eqnarray}
Here, $\kappa=1/T_1$ is the single photon loss rate, and $\alpha_0$ is the initial coherent state amplitude. 

Alternatively, we can prepare an initial Fock state $|1\rangle$ (Appendix~\ref{app:fock1}) and monitor its population decay analogous to a $T_1$-measurement of conventional qubits [Fig.~\ref{fig:3}(c)]. However, in both cases, the measured decay exhibits a clear deviation from the exponential behavior expected for a constant relaxation rate, suggesting the presence of additional relaxation dynamics.

Non-exponential decay has been previously observed in superconducting qubit experiments, and it has been attributed to either quasiparticles~\cite{pop2014, vool_non-poissonian_2014, yan2016flux, gustavsson_suppressing_2016} or TLS defects~\cite{klimov2018fluctuations,burnettDecoherenceBenchmarkingSuperconducting2019, spiecker_solomon_2024, odeh_non-markovian_2025, goslingProbingMemorySuperconducting2026, fechantSuperconductingCircuitsHost2026}. Josephson junction arrays are particularly susceptible to quasiparticle-induced dissipation, as quasiparticles in the superconducting electrodes can tunnel across the junctions and absorb energy from the circuit mode. Fluctuations in the quasiparticle population therefore give rise to temporal variations in the energy-relaxation rate. When these fluctuations occur between measurement repetitions, averaging over different relaxation rates can produce an apparent non-exponential decay~\cite{pop2014, gustavsson_suppressing_2016}, consistent with the behavior observed in our measurements.

We model the quasiparticle dependent total decay rate following Refs.~\cite{pop2014, gustavsson_suppressing_2016} as
\begin{eqnarray}
    \kappa(N_{\text{qp}}) = \kappa_\mathrm{R}+N_{\text{qp}}\tilde\kappa_{\text{qp}}
    \label{eq:kappa_qp},
\end{eqnarray}
where $N_{\text{qp}}$ is the number of quasiparticles in the array, $\tilde\kappa_{\text{qp}}$ represents the decay rate due to a single quasiparticle, and $\kappa_\mathrm{R}$ accounts for residual decay through other loss channels. Fluctuations in $N_{\text{qp}}$ lead to variations in the total relaxation rate between measurement repetitions. Therefore, the measured state populations $P_i(t)$, with $i=(0,1)$, represent averages over the quasiparticle-number distribution. Assuming that the quasiparticle number follows a Poisson distribution~\cite{pop2014} with mean $\lambda$, the average single-photon Fock-state population is
\begin{eqnarray}
    \langle P_1(t)\rangle = e^{-\kappa_\mathrm{R}t}\exp\left[\lambda\left(e^{-\tilde\kappa_{\text{qp}}t}-1\right)\right].
    \label{eq:decay_qp}
\end{eqnarray}
In the same way, we can insert Eq.~(\ref{eq:kappa_qp}) into Eq.~(\ref{eq:decay}) and take the expected value over $N_{\text{qp}}$ to obtain $\langle P_0(t)\rangle$.

The model reproduces the observed non-exponential decay of both the single-photon Fock-state and the coherent state with similar parameters [Fig.\ref{fig:3}(b)-(c)]. Focusing on the Fock-state decay, the model fits with parameters $\lambda =0.76\pm0.07$, $\widetilde T_{\text{qp}}=1/\tilde\kappa_{\text{qp}}=(141\pm17)$~\textmu s and $T_{\mathrm{R}}=1/\kappa_\mathrm{R}=(538\pm30)$~\textmu s [Fig.~\ref{fig:3}(c)]. For all three measured devices, the fitted parameters give $\lambda\tilde\kappa_{\text{qp}}/\kappa_R > 2$ indicating that the mean quasiparticle-associated relaxation rate greatly exceeds the residual relaxation rate. This result suggests that quasiparticle-induced dissipation constitutes a significant contribution to the total energy relaxation, which motivates gap engineering and quasiparticle trapping~\cite{connollyCoexistenceNonequilibriumDensity2024, mcewen2024resisting}. We define an effective relaxation time $T_{1/e}$ as the time at which $\langle P_1(t)\rangle$ decreases to $1/e$ of its initial value. For the data shown in Fig.~\ref{fig:3}(c) this gives $T_{1/e}=(218\pm3)$~\textmu s corresponding to an effective quality factor of $Q=\omega_{J} T_{1/e}=(4.65\pm0.07)\times10^6$. Repeated measurements over a 16-hour window average to $Q = (3.88\pm0.75)\times10^6$ (Appendix~\ref{app:t1}). The results of the three measured devices are summarized in Appendix~\ref{app:params}. The consistency of the fitted parameters across devices and the persistence of non-exponential decay across cooldowns support quasiparticle dynamics over TLS defects as the underlying mechanism.

When comparing the transmission-line-coupled and bosonic qubit JARs, a clear discrepancy in quality factors is observed, which may be attributed to differences in their coupling to the electromagnetic environment. Direct coupling to the transmission line may increase the susceptibility of the JARs to external radiation, leading to enhanced quasiparticle generation and associated relaxation losses. In contrast, the bosonic-qubit JARs are more effectively isolated from the environment through two effective band-pass filters formed by the readout and transmon circuits, potentially suppressing quasiparticle-induced dissipation.

Finally, we characterize the phase coherence of the JARs using a Ramsey-type measurement of a coherent state with amplitude $|\alpha|\approx0.83$. An effective detuning is implemented through virtual phase-space rotations which produces decaying Ramsey oscillations. The measured signal exhibits additional weak beating, which may originate from the residual Kerr nonlinearity of the JAR, resulting in different phase accumulation rates among the Fock-state components. Fitting the dominant oscillation with a single-frequency exponentially decaying sinusoid yields an effective coherence time of $T_2\approx100~\text{\textmu s}$.

\section{\label{sec:conclusion}Conclusion}

In this work, we have demonstrated Manhattan-style Josephson junction arrays as compact, low-loss inductive elements for superconducting quantum circuits. By incorporating the arrays into lumped-element resonators, we measure internal quality factors exceeding $10^6$ at the single-photon level. Further characterization in bosonic-qubit architectures reveals average quality factors exceeding $3.5\times10^6$ and phase-coherence times of approximately $100~\text{\textmu s}$. In addition, we measure the anharmonicity of the JARs to be in the order of few tens of kHz, confirming their weakly nonlinear nature. We also observe non-exponential energy relaxation, suggesting a contribution from non-equilibrium quasiparticles. The higher quality factors measured in the bosonic-qubit configuration suggest that the electromagnetic environment and isolation from the transmission line influence the observed losses. Overall, our results demonstrate the suitability of Manhattan-style fabrication for realizing compact, low-loss Josephson junction arrays and highlight their potential for integration into high-coherence superconducting circuits, including bosonic-qubit architectures.

\begin{acknowledgments}
We acknowledge the provision of facilities by Aalto University and VTT at OtaNano - Micronova Nanofabrication Centre. We would like to thank Harri Pohjonen, Oskari Puusaari and Florian Blanchet for technical assistance. This work was funded by the EU Chips Joint Undertaking, under grant agreement No. 101286304 'SUPREME', the Research Council of Finland under grant agreement No. 359284 'Finnish Quantum Flagship', and the Business Finland Project 'Quantum Leap'.

\end{acknowledgments}

\appendix

\section{\label{app:params}Device parameters}

\begin{table}[ht]
\caption{\label{tab:params}Measured and extracted parameters for the bosonic-qubit junction-array resonators (JARs) and their ancilla transmons. Listed frequencies correspond to the Hamiltonian in Eq.~(\ref{eq:H_tot}). Uncertainties (where given) are standard deviations in repeated measurements.}
\begin{ruledtabular}
\begin{tabular}{cccc}
\textrm{Parameter}& \textrm{Device A}& \textrm{Device B}& \textrm{Device C} \\
\colrule
$\textrm{gap}$ (\textmu m) & 80 & 80 & 10\\
$N$ & 50 & 50 & 50\\
$\omega_J/2\pi$ (GHz) & 3.396 & 3.611 & 3.559\\
$\omega_t/2\pi$ (GHz) & 4.215 & 5.016 & 4.475\\
$\omega_r/2\pi$ (GHz) & 6.427 & 6.427 & 6.665\\
$K_t/2\pi$ (MHz) & -130.5 & -124.0 & -127.4\\
$\chi_{Jt}/2\pi$ (MHz) & -1.16 & -0.37 & -1.02\\
$g_{Jt}/2\pi$ (MHz) & 50 & 52 & 53\\
$\kappa_r$ (kHz) & 190 & 200 & 250\\
$\lambda$ & 0.96$\pm$0.28 & 1.00$\pm0.45$ & 0.63$\pm$0.18\\
$\widetilde T_{\text{qp}}$ (\textmu s) & 148$\pm$30 & 171$\pm$61 & 109$\pm$40\\
$T_\mathrm{R}$ (\textmu s) & 530$\pm$101 & 479$\pm$173 & 413$\pm$87\\
$T_{1/e}$ (\textmu s) & 182$\pm$35 & 175$\pm$30 & 200$\pm$38\\
$Q/10^6$ & 3.88$\pm$0.75 & 3.97$\pm$0.68 & 4.47$\pm$0.85\\
$T_2^{\mathrm{coh}}$ (\textmu s) & 103$\pm$19 & 78$\pm$9 & 64$\pm5$\\
\colrule
\textit{Transmon} & & & \\
$T^\mathrm{t}_1$ (\textmu s) & 141$\pm$24 & 66 & 112\\
$T^\mathrm{t}_{2R}$ (\textmu s) & 140$\pm$50 & 54 & 92$\pm$18\\
\end{tabular}
\end{ruledtabular}
\end{table}
Table~\ref{tab:params} lists the measured device parameters for the bosonic qubit JARs. The tabulated frequencies correspond to the Hamiltonian
\begin{eqnarray}
    H_{tot} &&= \hwata{J} + \hwata{t} + \hwata{r} \nonumber
    \\
    &&\quad + \kerr{J} + \kerr{t} \nonumber
    \\
    &&\quad + \xKerr{J}{t} + \xKerr{r}{t}
    \label{eq:H_tot}.
\end{eqnarray}
The above Hamiltonian ignores the self-Kerr term of the readout resonator and the cross-Kerr $\chi$ between the JAR and the readout. These terms are small compared to the other terms. The subscripts $J$, $t$, $r$ refer to the JAR, transmon and readout resonator, respectively. The gap refers to the etched gap between the center metal and the ground plane, and $N$ refers to the number of junctions.

\section{\label{app:fab}Array fabrication}
The fabrication process begins with base-wire patterning, in which a 200-nm-thick niobium film on a high-resistivity silicon substrate is patterned by wet etching~\cite{gutierrez2026sc}. Next, the Josephson junction arrays are fabricated using the Manhattan technique with a bilayer resist stack of approximately 1.1~\textmu m total thickness. The resist thickness represents a trade-off between the maximum achievable junction width and the overall compactness of the array. Increasing the resist thickness enables wider junctions but also increases the lateral shadow displacement during angled evaporation, requiring longer junction leads and consequently increasing the array footprint.

\begin{figure}[ht]
\includegraphics[width=\columnwidth]{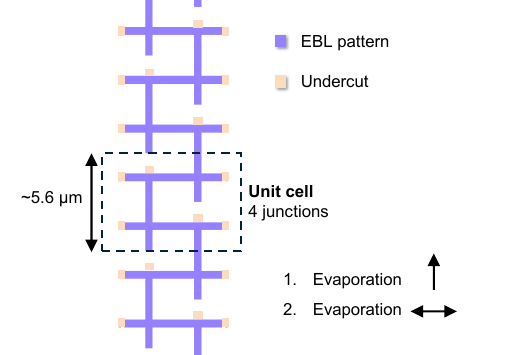}
\caption{\label{fig:fab} Electron-beam lithography mask pattern for the array fabrication. The undercut regions at the end of the junction leads improve the lift-off process.}
\end{figure}

The fabrication begins with the evaporation of a $50~\mathrm{nm}$ aluminum layer at a tilt angle of $45^\circ$, followed by in-situ oxidation to form the tunnel barrier. After rotating the sample by $90^\circ$, a second $50~\mathrm{nm}$ aluminum layer is then evaporated in two parts using evaporation tilt angles of $\pm45^\circ$. This multi-angle evaporation ensures coverage of both sides of the first aluminum layer, minimizing discontinuities in the junction chain. Equal thicknesses are used for both aluminum layers to maintain symmetric junction electrodes throughout the array, although asymmetric junction electrode thicknesses have been shown to suppress quasiparticle induced dissipation~\cite{mcewen2024resisting}.

Following evaporation, the resist is removed by lift-off to complete the junction array fabrication. A separate patching layer is subsequently deposited using the same lithographic process, preceded by ion milling to establish electrical contact between the junction array and the underlying Nb base metallization.

The junction array follows a compact square-wave geometry with uniformly spaced junctions, designed to minimize its footprint while maintaining a high fabrication yield. Each unit cell comprises four junctions and extends approximately $5.6~$\textmu m along the direction of the array (Fig.~\ref{fig:fab}). The unit-cell length increases slightly with junction width, making the overall array dimensions dependent on the target junction resistance. By optimizing the array geometry, it's possible to create junction arrays with junction density around 4 junctions per $4~$\textmu m along the direction of the array. The arrays investigated in this work have typical junction dimensions of approximately $420\times420~\mathrm{nm}^2$.

\section{\label{app:setup}Experimental setup}
\begin{figure}[ht]
\includegraphics[width=\columnwidth]{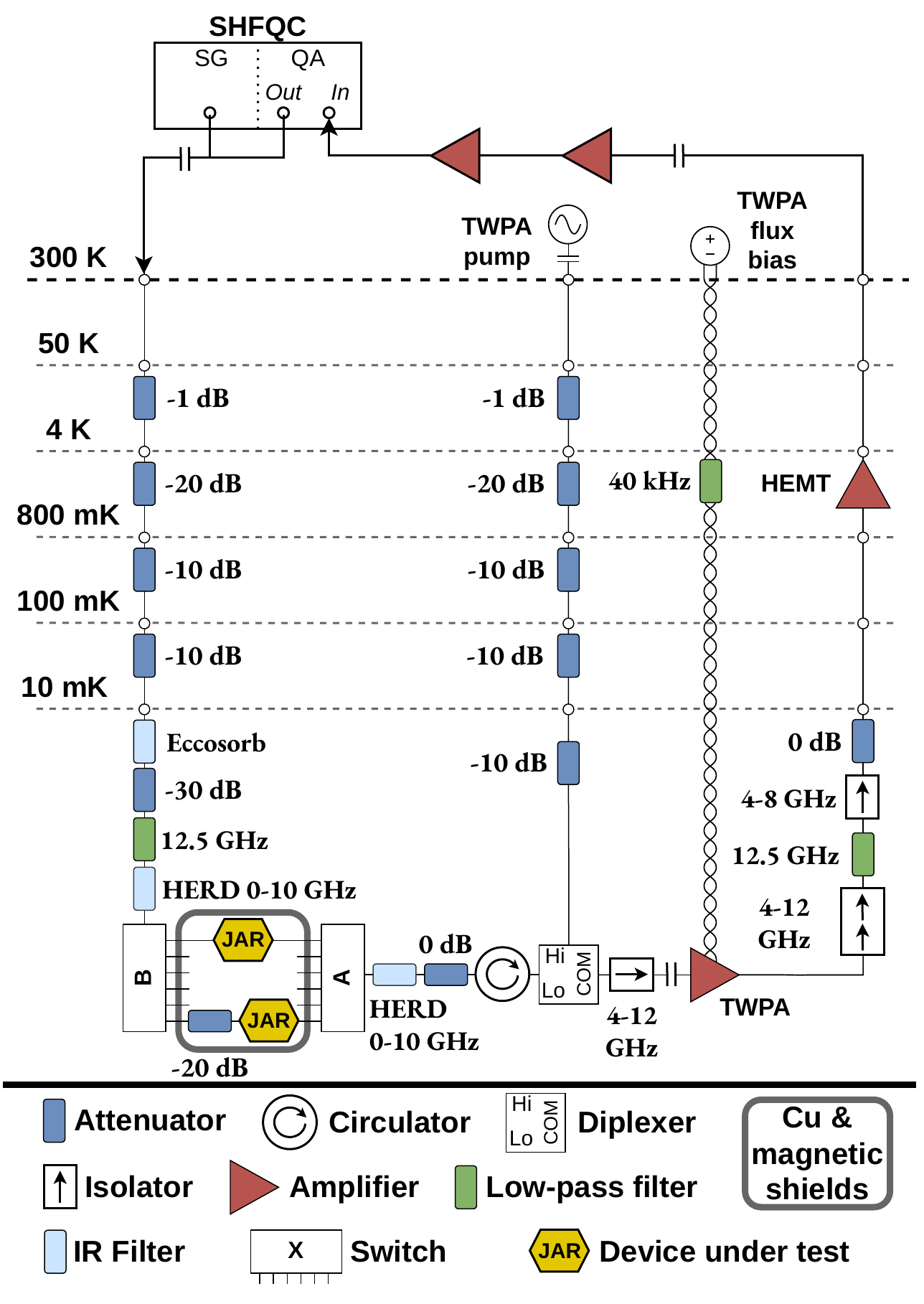}
\caption{\label{fig:setup}Simplified wiring diagram of the measurement setup, including input attenuation and filtering, the cryogenic amplification chain (TWPA and 4-K HEMT), and the room-temperature readout and control electronics.}
\end{figure}
Figure~\ref{fig:setup} presents a wiring diagram of the cryogenic and room-temperature measurement setup. The input wiring includes attenuators and infrared frequency filters~\cite{rehammar2023low}. The power at the device input port, used in calculating the photon number in the transmission-line coupled JARs, is estimated from the frequency-dependent attenuation of the coaxial cables in the cryostat measured at low temperature and the nominal attenuation of room-temperature and cryogenic components in the signal chain. The transmission-line-coupled JARs have an additional 20-dB attenuator in the input line whereas the bosonic-qubit JARs do not have this extra attenuation. The output amplification chain consists of a VTT-fabricated three-wave-mixing traveling-wave parametric amplifier (TWPA), followed by a high-electron-mobility transistor (HEMT) amplifier at the $4~\mathrm{K}$ stage and two additional room-temperature amplifiers. The experiment is controlled by a Zurich Instruments SHFQC. The sample is enclosed in a copper can within a cryogenic magnetic shield.

\section{Dielectric loss of the junction arrays}
We estimate an upper bound on the dielectric loss tangent of the $\mathrm{AlO_x}$ tunnel barriers by attributing the measured resonator losses entirely to dielectric dissipation in the Josephson junctions. For an array of $N=50$ identical junctions connected in series, the effective junction capacitance is $C_J/N$, yielding a dielectric participation ratio of $p_J=\frac{C_J}{NC}$, where $C_J $ is the capacitance of an individual junction and $C$ is the effective resonator capacitance. We estimate $C_J$ using the parallel-plate approximation, $C_J=\frac{\varepsilon_r\varepsilon_0 A}{d}$, where $\varepsilon_r = 9.8$, $A=420\times 420~\mathrm{nm^2}$, $d=2~\mathrm{nm}$, yielding $C_J = 8.8~\mathrm{fF}$. Using the measured quality factor $Q=4.47\times10^6$ (Table~\ref{tab:params}) and assuming that all dissipation originates from the junction dielectric, $\frac{1}{Q}=p_J\tan\delta_{\mathrm{AlO_x}}$, we obtain an upper bound of $\tan\delta_{\mathrm{AlO_x}}\lesssim1.3\times10^{-4}$. This estimate assumes identical junctions and neglects contributions from other loss mechanisms.

\section{Additional measurement data}

\subsection{\label{app:powersweep}Transmission-line-coupled JAR power sweeps}
\begin{figure}[ht]
\includegraphics[width=\columnwidth]{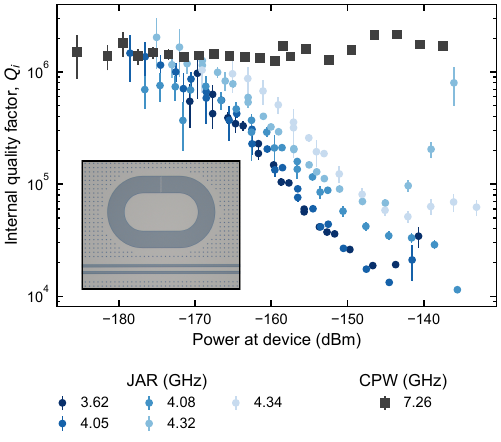}
\caption{\label{fig:powersweep}Extracted internal quality factor $Q_i$ versus drive power at the device for multiple transmission-line-coupled JARs and a reference coplanar waveguide (CPW) resonator (circle-fit analysis). All the devices are on the same chip. Error bars indicate fit uncertainty (smaller than markers when not visible). The swept power range corresponds to average photon numbers $0.0004-34$ for the CPW and roughly $0.001-100$ for the JARs.}
\end{figure}
Figure~\ref{app:powersweep} presents additional power-dependent measurements of several JARs fabricated on the same chip, together with a $\lambda/4$ coplanar waveguide (CPW) resonator for comparison. The CPW centre conductor width is 20~\textmu m and the gap to ground is 10~\textmu m, with coupling quality factor $Q_c\approx3\times10^5$ and resonance frequency 7.26 GHz. The CPW resonator maintains an internal quality factor exceeding $10^6$ across the displayed power range. For the JARs, power-dependent resonance broadening limits the reliability of the extracted internal quality factors at high input powers. At low powers, however, the JARs exhibit internal quality factors approaching and exceeding $10^6$. The data for the JAR at $4.32\,\mathrm{GHz}$ is used in Fig.~\ref{fig:2}. We have observed much poorer ($\times10^{-1}$) quality factors in a setup without adequate radiation shielding, further emphasizing the importance of shielding in suppressing quasiparticle induced dissipation.

\subsection{JAR Displacement calibration}
We calibrate the JAR displacement amplitude by applying displacement pulses of increasing signal-generator amplitude $V_0$ and measuring the resulting Fock-state populations. For an ideal coherent state $|\alpha\rangle$, the photon-number distribution is Poissonian,
\begin{eqnarray}
    P_n(\alpha) = e^{-|\alpha|^2} \frac{|\alpha|^{2n}}{n!}
    \label{eq:poisson}
\end{eqnarray}
where $\alpha$ is the coherent-state amplitude and $n$ denotes the photon number. By globally fitting the measured $P_n(V_0)$ for several $n$ with a single scale factor $k$, we obtain the calibration $\alpha = kV_0$. The measured populations show good qualitative agreement with the expected coherent-state distribution, indicating that the displacement pulses produce approximately coherent states despite the weak non-linearity of the JAR.

\begin{figure}[ht]
\includegraphics[width=\columnwidth]{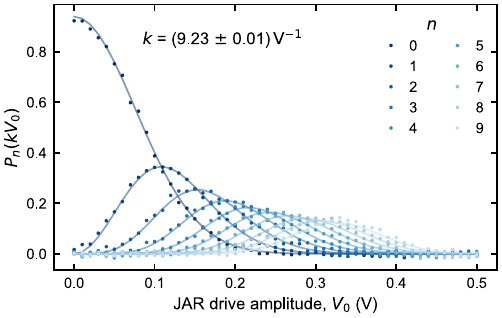}
\caption{\label{fig:amplitude}Displacement calibration for a bosonic-qubit JAR. Measured Fock-state populations $P_n$ versus signal generator amplitude $V_0$, which sets the resulting coherent state amplitude $\alpha=kV_0$. Solid curves show a global fit to the Poisson distribution in Eq.~(\ref{eq:poisson}) with a shared conversion factor $k$.}
\end{figure}

\subsection{\label{app:fock1}JAR Fock state 1 preparation}
\begin{figure}[!h]
\includegraphics[width=\columnwidth]{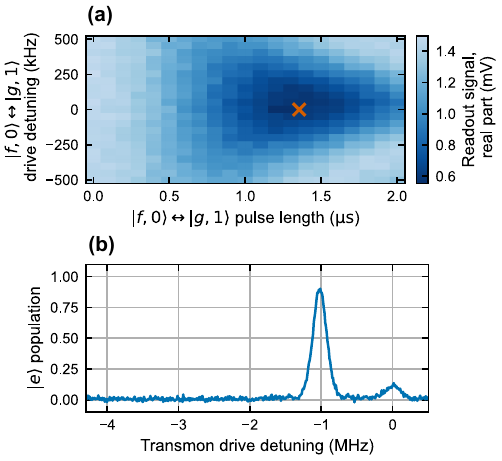}
\caption{\label{fig:fock1}Preparation of the JAR single-photon Fock state $|1\rangle$. (a) Chevron plot showing Rabi oscillations between the states $|f,0\rangle$ and $|g,1\rangle$. Lightest (darkest) regions correspond to the transmon in $|f\rangle$ ($|g\rangle$). The orange cross marks the point where $|g,1\rangle$ is reached. For final calibration, the measurement is repeated over a smaller region around the cross. (b) Photon-number-resolved two-tone spectroscopy of the ancilla transmon immediately after preparing the $|g,1\rangle$-state.}
\end{figure}
To prepare the single-photon Fock state $|1\rangle$ in the JAR, we first initialize the ancilla transmon in its second excited state $|f\rangle$ using consecutive $\pi$-pulses for the $|g\rangle\rightarrow|e\rangle$ and $|e\rangle\rightarrow|f\rangle$ transitions. We then drive the transition $|f,0\rangle\leftrightarrow|g,1\rangle$ at a frequency of $\omega_d=2\omega_t-K_t-\omega_J$, transferring the excitation from the transmon to the JAR~\cite{magnard2018fast}. The transition is calibrated by optimizing the drive frequency and pulse duration around their expected values [Fig.~\ref{fig:fock1}(a)]. The resulting state preparation is verified through photon-number-resolved spectroscopy of the transmon. Following the transfer pulse, the spectrum exhibits a pronounced peak corresponding to the JAR Fock state $|1\rangle$, together with a small residual vacuum-state population [Fig.~\ref{fig:fock1}(b)]. The residual population is attributed to energy relaxation during the relatively long transfer pulse (1.4~\textmu s) and during the spectroscopy pulse (6~\textmu s), which limit the state-preparation fidelity.

\subsection{\label{app:t1}Time variation of JAR relaxation time}
Figure~\ref{app:t1} shows the variation of the recorded $\widetilde{T}_{\text{qp}}$, $T_\mathrm{R}$, and $T_{1/e}$ over a period of several hours for the device A with initial Fock state $|1\rangle$. The characteristic decay times exhibit some variation over time, that is typical for Josephson junction based devices.
\begin{figure}[!htb]
\includegraphics[width=0.9\columnwidth]{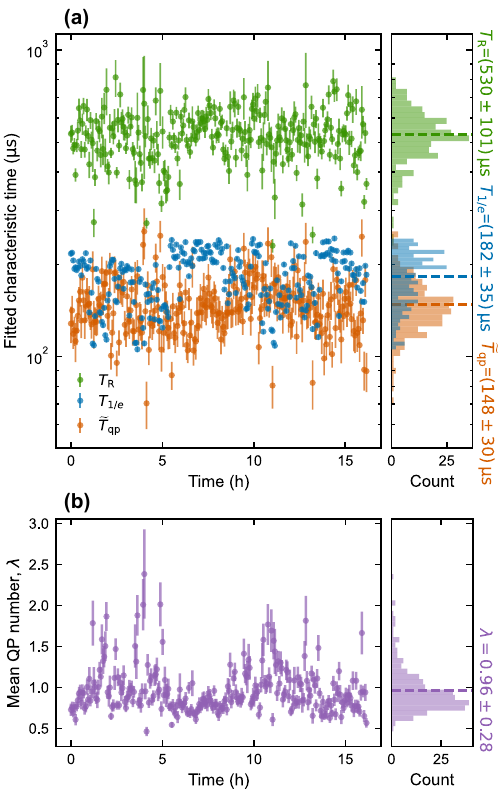}
\caption{\label{fig:t1}Time variation of JAR relaxation parameters for device A over repeated measurements. $T_{1/e}$ is defined by $P_1(T_{1/e})=1/e$. $\widetilde{T}_{\mathrm{qp}}$ and $T_{\mathrm{R}}$ are obtained from fits to Eq.~(\ref{eq:decay_qp}). Error bars show fit uncertainty (for $T_{1/e}$, smaller than the markers). Dashed lines indicate the average values that are given numerically on the right of the axes.}
\end{figure}

\clearpage

\providecommand{\noopsort}[1]{}\providecommand{\singleletter}[1]{#1}%

\end{document}